\documentclass[reprint,amsmath,amssymb,aps,nofootinbib,showkeys]{revtex4-2}

\usepackage{graphicx}
\usepackage{dcolumn}
\usepackage{bm}
\usepackage{hyperref}
\usepackage{amsmath}
\usepackage{braket}

\usepackage{standalone}
\usepackage{circuitstyle}
\usepackage{overpic}
\usepackage{dsfont}
\usepackage[caption=false]{subfig}

\begin{document}


\title{Jet tagging with a single qubit}


\author{Yvonne Peters}
\author{Ethan Simpson}
\author{Zihan Zhang}
 \email{zihan.zhang@manchester.ac.uk}
\affiliation{
 Department of Physics and Astronomy, University of Manchester, Manchester M13 9PL, UK
}

\date{\today}

\begin{abstract}
In high-energy collider experiments, jet tagging identifies the type of particle that initiated a jet.
Recent advances in quantum hardware have motivated the exploration of quantum machine learning for jet tagging, in which a jet is typically encoded into a register of multiple qubits.
We present a quantum circuit that performs jet tagging using a single qubit.
The kinematics of each jet constituent are encoded as rotations of the qubit, allowing the circuit to use all constituents without being limited by the register width of present quantum devices.
We demonstrate that our approach outperforms existing quantum machine learning jet taggers in both top quark tagging and quark--gluon tagging.
In top quark tagging, our approach also exceeds the published performance of two classical deep-learning jet taggers while using $10^4$ times fewer trainable parameters, making it, to our knowledge, the first quantum jet tagger to exceed the published benchmark performance of classical deep-learning taggers.
\end{abstract}


\maketitle


\section{\label{sec:intro}Introduction}
High-energy proton--proton collisions at the Large Hadron Collider (LHC)~\cite{Evans:2008zzb} produce abundant light quarks and gluons, and rarer heavy resonances like top quarks, $W$ and $Z$ bosons, and the Higgs boson. 
Quarks and gluons, whether produced directly or in the decays of these heavy particles, emit quantum chromodynamic (QCD) radiation and hadronise, resulting in collimated sprays of hadrons.
These sprays are clustered by jet reconstruction algorithms into experimental objects known as jets, which serve as proxies for the underlying quarks and gluons in physics analyses~\cite{salam2010towards}.
Whilst most jets originate from a single light quark or gluon, the hadronic decay products of a heavy particle produced at high transverse momentum can become sufficiently collimated to be reconstructed as a single large-radius jet.

Identifying the initiating particle of a jet, a task known as \textit{jet tagging}, is essential for analysing high-energy collider data.
Early approaches to jet tagging relied on high-level, physics-motivated observables that characterise the internal structure of a jet~\cite{Thaler:2010tr,Larkoski:2013eya}, which were subsequently used as inputs to multivariate classifiers~\cite{PhysRevD.83.074023}.
Successive advances in machine learning (ML) have enabled jet taggers to learn directly from the low-level kinematics of individual jet constituents---the reconstructed particles clustered into the jet---substantially improving classification performance~\cite{Komiske:2018cqr,Qu:2019gqs,Gong:2022lye,Qu:2022mxj}.
Constituent-based deep-learning taggers are now deployed by the ATLAS and CMS experiments, improving background rejection and the precision of flagship physics measurements~\cite{ATLAS:2025dkv,CMS:2024fdo}.

Quantum computers offer a fundamentally different paradigm for computation, motivating growing interest in quantum machine learning (QML) for jet tagging.
Existing approaches rely on multi-qubit architectures.
The one-particle--one-qubit (1P1Q) circuit~\cite{Bal:2025ydm} and the quantum graph neural network (QGNN)~\cite{Jobilal:2026iue} encode each jet constituent on a dedicated qubit.
The quantum tree-topology network (QTTN)~\cite{Napolitano:2026gge} instead reclusters the jet into a tree of sequential QCD splittings characterised by Lund-plane coordinates~\cite{Dreyer:2018nbf}, assigning one qubit to each splitting.
Because the qubit count of all these models grows with the number of encoded objects, and because they rely on error-prone two-qubit entangling gates, hardware noise restricts them to shallow circuits with few qubits~\cite{Preskill_2018}.
Consequently, they discard most of a jet's softer radiation, retaining only the few hardest constituents or splittings, whereas a jet in the ATLAS dataset used in this work~\cite{ATLAS:2024rua,ATLAS:2008xda} contains 56 constituents on average.

A single qubit with data re-uploading is sufficient to construct a universal classifier~\cite{Perez-Salinas:2019pjx}.
Inspired by this work, we introduce a single-qubit quantum circuit that tags jets using all of their constituents, eliminating both the growth of the qubit register with the jet and entangling-gate errors.
In our architecture, each constituent acts on the qubit as a rotation by an angle proportional to its energy, about an axis determined by its direction.
Benchmarked on open-access top quark~\cite{ATLAS:2024rua} and quark--gluon~\cite{Komiske:2018cqr,Komiske:2019data} tagging datasets, our circuit outperforms existing multi-qubit QML taggers on both tasks.
Moreover, in top quark tagging, it exceeds the published performance of two established classical deep-learning taggers while using about $10^{4}$ times fewer trainable parameters.
We make no claim of quantum advantage: a single-qubit circuit can be simulated classically at a cost linear in the number of constituents.
The contribution of this work is instead an encoding whose qubit count and number of trainable parameters are independent of the constituent multiplicity, which overcomes the scalability issues of multi-qubit approaches.

\section{\label{sec:methods}Methods}

\begin{figure*}[!ht]
    \centering
    \input{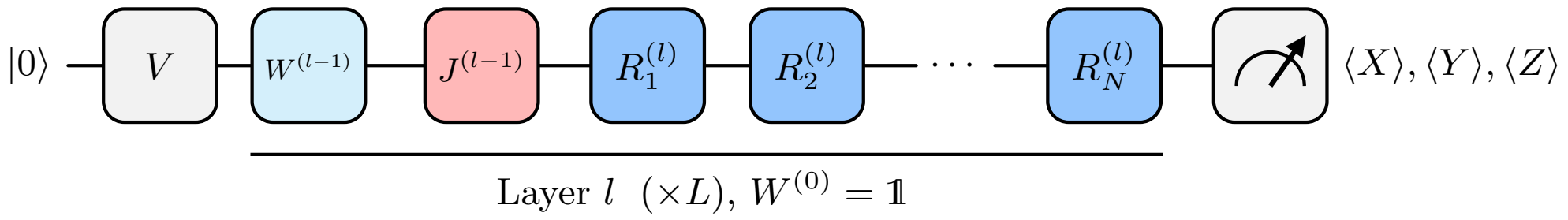}
    \caption{A single-qubit circuit for jet tagging. After a trainable initial rotation gate $V$, each of the $L$ layers consists of a data-independent trainable ${\rm SU}(2)$ gate $W^{(l-1)}$, shown in cyan, with $W^{(0)} = \mathds{1}$; a jet-encoding gate $J^{(l-1)}$ in red; and $N$ constituent rotation gates, $R^{(l)}_i$, in blue.
    The expectation values $\langle X \rangle$, $\langle Y \rangle$, and $\langle Z \rangle$ are measured at the output.}
    \label{fig:circuit}
\end{figure*}

We present a single-qubit circuit for jet tagging, shown in Fig.~\ref{fig:circuit}.
The circuit applies a sequence of rotations to an initialised qubit, where the rotations correspond to the kinematic embedding of jet-level and constituent-level information.
The constituents are defined in the jet basis, a set of axes defined by the jet kinematics, as described in Section~\ref{sec:methods:subsec:basis}.
Section~\ref{sec:methods:subsec:pulse} defines the qubit rotation associated with each constituent and the order in which the rotations are applied.
Section~\ref{sec:methods:subsec:circuit} presents the complete circuit, combining the constituent qubit rotations with jet-encoding gates and data-independent trainable gates.
The tagging score is computed from the expectation values of the three Pauli operators measured at the output of the circuit.
The implementation and the training are described in Section~\ref{sec:methods:subsec:configs}.

\subsection{\label{sec:methods:subsec:basis} Jet basis}

The circuit takes as input the energies and momenta of the jet constituents.
Each jet constituent $i$ is treated as massless and Lorentz boosted to the rest frame of the jet.
In this frame, the kinematics of each constituent are fully specified by its energy $E_i$ and its direction $\mathbf{n}_i$.
The rest-frame energy fraction of the constituent is defined as $e_i = E_i / m_J$, where $m_J$ is the invariant mass of the jet computed from its constituents, such that
\begin{equation}
    \label{eq:rest_frame}
    \sum_i e_i = 1, \quad \text{and} \quad \sum_i e_i \mathbf{n}_i = (0,0,0).
\end{equation}
At the LHC, jets are produced over a wide range of momenta, and the boost of a jet changes the energies and the angular spread of its constituents in the laboratory frame.
The rest frame removes this boost, so that $e_i$ and $\mathbf{n}_i$ describe only the internal structure of the jet.

The trainable parameters of the circuit are shared by all jets, so the axes along which the directions $\mathbf{n}_i$ are decomposed must have the same meaning for every jet.
We therefore define them from the jet itself, as the eigenvectors of the \textit{momentum tensor}~\cite{Parisi:1978eg,Donoghue:1979vi,Dasgupta:2003iq}, which in the massless limit can be expressed as
\begin{equation}
    \label{eq:momentum_tensor}
    \Theta = \sum_i e_i \mathbf{n}_i \mathbf{n}^\top_i .
\end{equation}
This object is a real, symmetric $3\times3$ matrix, possessing three real eigenvalues and an orthonormal basis of eigenvectors.
Since $\Theta$ is linearly weighted by the energy fraction $e_i$, it is infrared and collinear (IRC) safe~\cite{Dasgupta:2003iq}.
It is also positive semi-definite with $\operatorname{Tr}\Theta = 1$, so its eigenvalues satisfy $\lambda_1 \ge \lambda_2 \ge \lambda_3 \ge 0$ and $\lambda_1 + \lambda_2 + \lambda_3 = 1$.

The corresponding orthonormal eigenvectors $\hat{\mathbf{e}}_k$ form the \textit{jet basis} $\mathcal{B} = (\hat{\mathbf{e}}_1, \hat{\mathbf{e}}_2, \hat{\mathbf{e}}_3)$.
Each $\hat{\mathbf{e}}_k$ is defined only up to a sign, which must be fixed by a convention built from the jet itself.
To this end, we use the moments of the \textit{energy flow}~\cite{Tkachov:1995kk,Gur-Ari:2011avd} along each axis $\hat{\mathbf{e}}_{k}$, which characterise the angular distribution of the energy in the jet rest frame:
\begin{equation}
    \mu_p(\hat{\mathbf{e}}_k) = \sum_i e_i (\mathbf{n}_i \cdot \hat{\mathbf{e}}_k)^p \,.
    \label{eq:moment}
\end{equation}
The first moment, $\mu_1(\hat{\mathbf{e}}_k)$, vanishes by Eq.~\ref{eq:rest_frame}; the second moment, $\mu_2(\hat{\mathbf{e}}_k) = \lambda_k$, is invariant under $\hat{\mathbf{e}}_k \to -\hat{\mathbf{e}}_k$.
We therefore use the third moment, $\mu_3(\hat{\mathbf{e}}_k)$, the lowest non-vanishing moment that changes sign with $\hat{\mathbf{e}}_k$, and choose the signs of $\hat{\mathbf{e}}_1$ and $\hat{\mathbf{e}}_2$ such that $\mu_3(\hat{\mathbf{e}}_1) > 0$ and $\mu_3(\hat{\mathbf{e}}_2) > 0$, so that each axis points towards the more collimated side of the energy flow.
The third axis, $\hat{\mathbf{e}}_3 = \hat{\mathbf{e}}_1 \times \hat{\mathbf{e}}_2$, completes a right-handed basis.
We write
\begin{equation}
    \label{eq:n_tilde}
    \tilde{\mathbf{n}}_i = \left( n_{i,1},\; n_{i,2},\; n_{i,3} \right), \qquad n_{i,k} = \mathbf{n}_i\cdot \hat{\mathbf{e}}_k ,
\end{equation}
for the components of the constituent direction $\mathbf{n}_i$ in the jet basis.
In this basis, the energy flow of the jet is largest along $\hat{\mathbf{e}}_1$ and smallest along $\hat{\mathbf{e}}_3$, so most of the energy flow lies in the plane of $\hat{\mathbf{e}}_1$ and $\hat{\mathbf{e}}_2$.

\subsection{\label{sec:methods:subsec:pulse} Constituent rotation}

Each constituent of the jet acts on the qubit as a single ${\rm SU}(2)$ rotation.
For constituent $i$, with energy fraction $e_i$ and direction $\tilde{\mathbf{n}}_i$ in the jet basis, this rotation is defined as
\begin{equation}
    \label{eq:pulse}
    R_i = \exp{
        \left( -\frac{i}{2}\, e_i \; \mathbf{g}(\tilde{\mathbf{n}}_i) \cdot {\bm\sigma} \right)
    },
\end{equation}
where $\bm\sigma = (\sigma_1, \sigma_2, \sigma_3)$ are the three Pauli matrices.
The vector $\mathbf{g}(\tilde{\mathbf{n}}_i) \in \mathbb{R}^3$ defines the axis of the rotation, and the rotation angle, $e_i\vert\mathbf{g}(\tilde{\mathbf{n}}_i)\vert$, is proportional to the energy fraction of the constituent.
To make the rotation trainable, we parametrise $\mathbf{g}(\tilde{\mathbf{n}}_i)$ as a polynomial expansion in the direction of the constituent, and keep terms up to degree two:
\begin{equation}
    \label{eq:pulse_axis}
    \mathbf{g}(\tilde{\mathbf{n}}) = \mathsf{A}\,\tilde{\mathbf{n}} + \mathsf{B}\,\tilde{\mathbf{n}}^{\otimes 2} ,
\end{equation}
where $\mathsf{A}\in\mathbb{R}^{3\times3}$ and $\mathsf{B}\in\mathbb{R}^{3\times3\times3}$ are two trainable tensors of rank two and rank three, respectively.
They are shared by all jet constituents in a layer and they are the same for all jets.
In components, $g_k(\tilde{\mathbf{n}}) = \sum_{a} A_{ka}\, \tilde{n}_a + \sum_{a,b} B_{kab}\, \tilde{n}_a \tilde{n}_b$: $\tilde{\mathbf{n}}$ is contracted with the second index of $\mathsf{A}$, and $\tilde{\mathbf{n}}^{\otimes 2}$ with the last two indices of $\mathsf{B}$.
Since $\tilde{n}_a \tilde{n}_b$ is symmetric in $a$ and $b$, we take $B_{kab} = B_{kba}$ without loss of generality.
This leaves $\mathbf{g}$ with 27 trainable parameters, 9 in $\mathsf{A}$ and 18 in $\mathsf{B}$.
Whilst higher-order terms are possible in the expansion in Eq.~\ref{eq:pulse_axis}, we choose to truncate at degree two, as the inclusion of terms of degree three and four did not improve performance whilst introducing 21 and 27 additional trainable parameters, respectively.

Each layer $l$ of the circuit accommodates all $N$ constituents of the jet as a product of constituent rotations:
\begin{equation}
    \label{eq:pulse_prod}
    P^{(l)} = R^{(l)}_N \cdots R^{(l)}_2\, R^{(l)}_1\, ,
\end{equation}
where constituent rotation $R^{(l)}_1$ acts on the qubit first, and each $P^{(l)}$ has its own trainable tensors $\mathsf{A}^{(l)}$ and $\mathsf{B}^{(l)}$.
Rotations about different axes do not commute, so the product in Eq.~\ref{eq:pulse_prod}, and therefore the tagging score, depends on the order of the constituents.
We order the constituents by increasing azimuth about $\hat{\mathbf{e}}_3$,
\begin{equation}
    \label{eq:azimuth}
    \varphi_i = \operatorname{atan2}(n_{i,2}, n_{i,1}) \in (-\pi, \pi] ,
\end{equation}
such that the sequence sweeps once around the plane normal to $\hat{\mathbf{e}}_3$, starting opposite the dominant axis $\hat{\mathbf{e}}_1$.
Constituents with equal azimuth are then ordered by increasing $n_{i,3}$.
With this ordering, collinear constituents are adjacent in the sequence: they share the same direction and hence the same $\mathbf{g}$, so their rotations commute.
Their product is therefore a single rotation, $R_j R_i = \exp[-\tfrac{i}{2}\,(e_i + e_j)\; \mathbf{g}(\tilde{\mathbf{n}}_i) \cdot \bm{\sigma}]$, identical to that of one constituent carrying their summed energy fraction.
The property of \textit{collinear safety}, where each $P^{(l)}$ is insensitive to the splitting of one constituent into two collinear constituents, therefore arises naturally from the chosen ordering.
For a soft constituent with $e_i \to 0$, Eq.~\ref{eq:pulse} reduces to the identity and leaves the qubit state unchanged, so constituent rotations are insensitive to soft emissions, 
a property known as \textit{infrared safety}.
Each $P^{(l)}$ is therefore IRC safe, an attractive property for a jet tagger as it may reduce sensitivity to the modelling of soft and collinear radiation and to the effects of hadronisation~\cite{Komiske:2018cqr}.
By contrast, ordering by constituent energy does not place collinear constituents adjacent and so violates collinear safety.

\subsection{\label{sec:methods:subsec:circuit} Circuit}

The complete circuit, shown in Fig.~\ref{fig:circuit}, consists of layers of constituent rotations (Eq.~\ref{eq:pulse_prod}) interleaved with trainable data-independent single-qubit gates and jet-encoding gates to increase the expressive power of the circuit.
The qubit is initialised in the state $V\vert0\rangle$, where $V$ is a trainable single-qubit rotation.
The final quantum state of the qubit is given by
\begin{equation}
    \vert\psi\rangle = P^{(L)} \left(\prod_{l=1}^{L-1} J^{(l)} W^{(l)} P^{(l)}\right) J^{(0)} V \vert0\rangle ,
    \label{eq:circuit}
\end{equation}
where the elements of the product are ordered with $l$ decreasing from left to right, so that layer $1$ acts first.
Between layers $l$ and $l+1$, a trainable, data-independent ${\rm SU}(2)$ gate $W^{(l)}$ is applied to the qubit, followed by a jet-encoding gate $J^{(l)}$.
For $L=1$, Eq.~\ref{eq:circuit} reduces to $\vert\psi\rangle = P^{(1)} J^{(0)} V\vert0\rangle$.

The jet-encoding gates explicitly introduce two jet-level variables that provide additional discriminating power: the jet mass $m_J$ and the constituent multiplicity $N$.
They are defined as
\begin{eqnarray}
    J^{(l)} &=& \exp{
        \left( -\frac{i}{2} \ln\frac{N}{N_{\mathrm{ref}}} \; \bm{\nu}^{(l)} \cdot {\bm\sigma} \right)
    } \nonumber \\ 
    && \quad\quad \times \exp{
        \left( -\frac{i}{2} \ln\frac{m_J}{m_{\mathrm{ref}}} \; \bm{\mu}^{(l)} \cdot {\bm\sigma} \right)
    },
    \label{eq:jet_gate}
\end{eqnarray}
where $\bm{\nu}^{(l)}, \bm{\mu}^{(l)} \in \mathbb{R}^3$ are two trainable vectors.
The logarithm compresses the wide ranges of $N$ and $m_J$ and maps equal relative changes in either to equal rotation angles.
We set the reference values to $m_{\mathrm{ref}} = 172.5$~GeV, close to the top quark mass, and $N_{\mathrm{ref}} = 50$, between the mean constituent multiplicities of the two datasets considered in Section~\ref{sec:results}.
For $l=0$, we introduce only two parameters, setting $\bm{\mu}^{(0)} = (0, 0, a_m)$ and $\bm{\nu}^{(0)} = (a_N, 0, 0)$ with trainable coefficients $a_m$ and $a_N$.
For $l \geq 1$, all components of $\bm{\mu}^{(l)}$ and $\bm{\nu}^{(l)}$ are trainable.
Although each layer $P^{(l)}$ is IRC safe, the full circuit is not, because $J^{(l)}$ depends explicitly on the constituent multiplicity $N$.
IRC safety is recovered by omitting the multiplicity-dependent factor of $J^{(l)}$.

The Bloch vector $\mathbf{r}_{\vert\psi\rangle}$ of the final quantum state is determined by measuring the qubit in the eigenbases of the three Pauli operators, that is, by single-qubit quantum state tomography~\cite{James:2001klt}:
\begin{equation}
    \label{eq:state_bloch_vec}
    \mathbf{r}_{\vert\psi\rangle} = \left(\langle X\rangle , \langle Y\rangle , \langle Z\rangle\right),
\end{equation}
where $\langle O\rangle = \langle\psi\vert O\vert\psi\rangle$ is the expectation value of the Pauli operator $O \in \{X, Y, Z\} \equiv \{\sigma_1, \sigma_2, \sigma_3\}$.
From the final Bloch vector, we compute the \textit{tagging score} of the jet,
\begin{equation}
    \label{eq:score}
    p = \mathbf{w} \cdot \mathbf{r}_{\vert\psi\rangle} + c \;,
\end{equation}
where $\mathbf{w}\in\mathbb{R}^3$ is a trainable readout vector and $c$ is a trainable shift.
Eq.~\ref{eq:score} is the expectation value of a single-qubit observable, whose interpretation on the Bloch sphere is discussed in Appendix~\ref{appendix:score}.

\subsection{\label{sec:methods:subsec:configs} Configurations and training}

The presented single-qubit circuit is implemented in the JAX~\cite{jax2018github} library.
Its single-qubit nature allows us to compute the final state of the qubit exactly, using the quaternion representation of ${\rm SU}(2)$.
Each constituent rotation gate is then stored as four real numbers rather than a complex $2\times2$ matrix, and composing two rotations requires 16 real multiplications instead of the 32 of a general complex matrix product, which reduces the cost of both training and inference.
The JAX implementation is validated by building alternative implementations in two standard quantum computing libraries, PennyLane~\cite{bergholm2022pennylaneautomaticdifferentiationhybrid} and Qiskit~\cite{javadiabhari2024quantumcomputingqiskit}.
The latter is also used to assess the circuit's feasibility on IBM quantum processors.
The source code is available on GitHub~\footnote{\url{https://github.com/tzuhanchang/QJet}}.

In Section~\ref{sec:results}, we present results for two configurations of the single-qubit circuit, which we refer to as \textit{nominal} and \textit{IRC-safe}.
The nominal configuration uses the full circuit of Eq.~\ref{eq:circuit}, including the encoding of the constituent multiplicity in $J^{(l)}$, which is not IRC safe.
The IRC-safe configuration omits the multiplicity-dependent factor of $J^{(l)}$, so that the full circuit is IRC safe.
It is further reduced to a minimal form by truncating Eq.~\ref{eq:pulse_axis} at degree one with $\mathsf{A}^{(l)} = a^{(l)} \mathds{1}$ and omitting $J^{(l)}$ for $l \geq 1$, so that each constituent rotates the qubit about its own direction $\tilde{\mathbf{n}}_i$ by the angle $a^{(l)} e_i$.
Both configurations are summarised in Table~\ref{tab:params}.

The constituent rotation gates and the jet-encoding gates are defined in exponential form and are not native gates of a quantum processor.
However, each of them is an element of ${\rm SU}(2)$ and can therefore be decomposed exactly into three rotations, $R_Z(\alpha)\, R_Y(\beta)\, R_Z(\gamma)$, which PennyLane and Qiskit then map onto the native gate set of a given quantum processing device.
We use $L=1$ for the IRC-safe configuration and $L=3$ for the nominal configuration, which gives 8 and 107 trainable parameters, respectively.
Both counts are several orders of magnitude below those of classical deep-learning taggers.
To our knowledge, the IRC-safe circuit has the smallest parameter count of any quantum jet tagger~\cite{Bal:2025ydm,Napolitano:2026gge,Jobilal:2026iue}.

\begin{table}[!ht]
    \caption{Gates of a single-qubit circuit with $L$ layers, their definitions, and their trainable parameters.
    The gates in the first block are common to the nominal and IRC-safe configurations, and both totals include them.
    The layer index of $w^{(l)}_{1,2,3}$ is omitted in the decomposition of $W^{(l)}$.}
    \label{tab:params}
    \begin{ruledtabular}
    \begin{tabular}{lccc}
    Gate & Definition & Parameters & $N_\mathrm{param}$ \\ \colrule
    \multicolumn{4}{l}{\textit{Common}} \\[2pt]
    $V$       & $R_Z(v_1)\, R_Y(v_2)$ & $v_1$, $v_2$ & 2 \\
    $W^{(l)}$ & $R_Z(w_3)\, R_Y(w_2)\, R_Z(w_1)$ & $w^{(l)}_{1,2,3}$ & $3(L-1)$ \\
    Readout   & Eq.~\ref{eq:score} & $\mathbf{w}$, $c$ & 4 \\ 
    Subtotal  & & & $3L+3$ \\[2pt] \colrule
    \multicolumn{4}{l}{\textit{Nominal}} \\[2pt]
    $P^{(l)}$ & Eq.~\ref{eq:pulse_prod} & $\mathsf{A}^{(l)}$, $\mathsf{B}^{(l)}$ & $27L$ \\
    $J^{(0)}$ & Eq.~\ref{eq:jet_gate} & $a_N$, $a_m$ & 2 \\
    $J^{(l \geq 1)}$ & Eq.~\ref{eq:jet_gate} & $\bm{\nu}^{(l)}$, $\bm{\mu}^{(l)}$ & $6(L-1)$ \\
    Total     & & & $36L-1$ \\[2pt] \colrule
    \multicolumn{4}{l}{\textit{IRC-safe}} \\[2pt]
    $P^{(l)}$ & Eq.~\ref{eq:pulse_prod} with $\mathsf{A}=a\mathds{1}$, $\mathsf{B}=0$  & $a^{(l)}$ & $L$ \\
    $J^{(0)}$ & Eq.~\ref{eq:jet_gate} & $a_m$ & 1 \\
    Total     & & & $4L+4$
    \end{tabular}
    \end{ruledtabular}
\end{table}

Training is performed with the Adam optimiser~\cite{kingma2017adammethodstochasticoptimization}, minimising the binary cross-entropy loss between the logistic transformation of the tagging score $p$ and the jet label, with a batch size of 256 for 100 epochs.
Each training optimises eight independently initialised parameter sets in parallel; the one with the highest validation AUC over all epochs is retained.
The learning rate is initialised to 0.02 and decays to 0.0004 over the full training, following a cosine schedule~\cite{loshchilov2017sgdrstochasticgradientdescent}.
Training the IRC-safe ($L=1$) and the nominal ($L=3$) configurations on $10^5$ jets takes approximately 25~s and 2~min, respectively, on an NVIDIA DGX Spark.


\begin{table*}[!ht]
    \caption{top quark tagging performance on the ATLAS open-access dataset~\cite{ATLAS:2024rua}. The table is sorted by decreasing AUC. The reported uncertainty is calculated as the quadrature sum of statistical uncertainty and standard error over ten random initialisations of network weights. 
    Classical tagger results are taken from \cite{ATLAS:2024rua}.}
    \label{tab:atlas}
    \begin{ruledtabular}
    \begin{tabular}{lcccccc}
     Model & $N_{\rm qubit}$ & $N_{\rm param}$ & AUC & Accuracy & ${\rm Rej}_{50\%}$ & ${\rm Rej}_{80\%}$ \\ \colrule
     \multicolumn{7}{l}{\textit{Quantum}} \\[2pt]
     Nominal $L=3$ & 1 & 107 & {0.914 $\pm$ 0.001} & {0.837 $\pm$ 0.001} & {37.8 $\pm$ 1.2} & {7.76 $\pm$ 0.13} \\
     IRC-safe $L=1$ & 1 & 8 & {0.843 $\pm$ 0.001} & {0.781 $\pm$ 0.001} & {13.3 $\pm$ 0.2} & {4.16 $\pm$ 0.05} \\
     QTTN & 7 & 268 & {0.806 $\pm$ 0.002} & {0.728 $\pm$ 0.002} & {7.84 $\pm$ 0.14} & {2.90 $\pm$ 0.03} \\
     QGNN & 5 & 30 & {0.594 $\pm$ 0.002} & {0.573 $\pm$ 0.002} & {2.83 $\pm$ 0.03} & {1.41 $\pm$ 0.01} \\
     1P1Q VQC & 10 & 32 & {0.543 $\pm$ 0.009} & {0.493 $\pm$ 0.005} & {2.22 $\pm$ 0.10} & {1.49 $\pm$ 0.04} \\
     \colrule
     \multicolumn{4}{l}{\textit{Classical}} \\[2pt]
     EFN~\cite{ATLAS:2024rua,Komiske:2018cqr} & --- & 959,251 & {0.894 $\pm$ 0.001} & {0.810 $\pm$ 0.001} & {23.8 $\pm$ 0.5} & {5.74 $\pm$ 0.07} \\
     ResNet 50~\cite{ATLAS:2024rua,resnet50} & --- & 1,499,585 & {0.872 $\pm$ 0.006} & {0.787 $\pm$ 0.006} & {18.4 $\pm$ 1.1} & {4.63 $\pm$ 0.2}
    \end{tabular}
    \end{ruledtabular}
\end{table*}

\section{\label{sec:results}Results}

We benchmark our single-qubit circuit against published quantum jet taggers, namely the 1P1Q variational circuit~\cite{Bal:2025ydm}, the QTTN~\cite{Napolitano:2026gge}, and the QGNN~\cite{Jobilal:2026iue}.
As no source code has been released for these taggers, we reimplement each of them following the descriptions in their original publications.
To validate our implementations, we train each on the dataset used in the original publication, and find the results to be consistent with those published, as shown in Appendix~\ref{appendix:reproduced}.
We consider two jet-tagging tasks: boosted top quark tagging, which distinguishes jets originating from hadronically decaying top quarks from those produced by QCD multijet processes, and quark--gluon tagging, which separates jets initiated by light quarks from those initiated by gluons.
All taggers are trained and compared on open-access datasets.
We use the ATLAS boosted top quark tagging dataset~\cite{ATLAS:2024rua} and the Energy Flow dataset~\cite{Komiske:2018cqr,Komiske:2019data} for the two tasks, respectively.
The ATLAS dataset consists of simulated proton--proton collisions at $\sqrt{s} = 13$~TeV, generated with Pythia~8~\cite{Bierlich:2022pfr} and passed through a full simulation of the ATLAS detector, including pile-up.
Top quark jets are reconstructed from simulated $Z' \to t\bar{t}$ events, while background jets are reconstructed from simulated QCD multijet events.
Jets are reconstructed from tracking and calorimeter information with the anti-$k_t$ algorithm~\cite{Cacciari:2008gp} with radius parameter $R = 1.0$, groomed with the Soft-Drop algorithm~\cite{Larkoski:2014wba}, and required to have a particle-level transverse momentum above 350~GeV.
The Energy Flow dataset consists of $Z(\to\nu\bar{\nu})+\mathrm{jet}$ events generated with Pythia~8 at $\sqrt{s} = 14$~TeV without detector simulation.
Anti-$k_t$ jets with $R = 0.4$ and transverse momentum between 500 and 550~GeV are labelled as light quark ($u$, $d$, $s$) or gluon.

We select jets with at least two constituents, since the rest frame of a jet with a single massless constituent is undefined.
From each dataset, we randomly sample $10^5$ jets for training, $10^4$ for validation and $10^5$ for testing, with each subset containing equal numbers of signal and background jets.
All quantum taggers in the following comparison are trained, validated, and tested on these sampled subsets, so that each is evaluated on the same jets.
The ATLAS dataset provides a training weight for each jet~\cite{ATLAS:2024rua}, which reweights the transverse momentum spectrum of the background jets to match the approximately flat spectrum of the signal jets.
For this dataset, the training loss of every tagger is weighted by these weights.
To account for the stochastic nature of network training, each tagger is trained ten times, with the parameters initialised from random seeds zero through nine.
For each metric, we report the mean over the ten runs, with a total uncertainty given by the sum in quadrature of the training and statistical uncertainties.
The training uncertainty, which arises from the random initialisation of the parameters, is evaluated as the standard error of the mean over the ten runs.
The statistical uncertainty is evaluated as the standard deviation of the metric over 1000 bootstrap resamples~\cite{ATLAS:2021kho} of the test jets.

We evaluate the performance of the taggers on the testing set using four metrics: the accuracy, the area under the receiver operating characteristic (ROC) curve, and the background rejection at two working points.
The accuracy is the number of correctly classified jets divided by the total number of jets, where a jet is predicted to be signal if its score exceeds a threshold of zero.
For any given threshold, the signal efficiency $\varepsilon_S$ (true positive rate) is the fraction of signal jets whose score exceeds the threshold, and the background efficiency $\varepsilon_B$ (false positive rate) is the corresponding fraction of background jets.
Varying the threshold traces out the ROC curve, which relates $\varepsilon_S$ to $\varepsilon_B$.
The area under this curve (AUC) summarises the performance over all thresholds, and equals 0.5 for a random classifier.
In physics analyses, however, a tagger is usually operated at a single working point on the ROC curve, defined by a fixed signal efficiency.
We therefore also quote the background rejection ${\rm Rej}_{\varepsilon_S} = 1/\varepsilon_B$ at the working points $\varepsilon_S = 50\%$ and $80\%$.

The top quark tagging performance on the ATLAS dataset is summarised in Table~\ref{tab:atlas}.
Both configurations of our single-qubit circuit outperform all three quantum baselines in every metric.
Among the baselines, the QTTN reaches an AUC of $0.806$, substantially better than the 1P1Q circuit ($0.543$) and the QGNN ($0.594$).
The IRC-safe configuration of our circuit achieves an AUC of $0.843$ with only eight trainable parameters, and improves the background rejection over the QTTN by a factor of 1.7 at $\varepsilon_S = 50\%$ and 1.4 at $\varepsilon_S = 80\%$.
The nominal configuration, with 107 parameters, raises the AUC to $0.914$ and improves the background rejection over the QTTN by a factor of 4.8 at $\varepsilon_S = 50\%$ and 2.7 at $\varepsilon_S = 80\%$.

Table~\ref{tab:atlas} also lists the published performance~\cite{ATLAS:2024rua} of two classical taggers, ResNet~50~\cite{resnet50} and the EFN~\cite{Komiske:2018cqr}.
The nominal configuration of our circuit exceeds the EFN by $0.020$ in AUC and by a factor of 1.6 in background rejection at $\varepsilon_S = 50\%$, with about $10^4$ times fewer trainable parameters.
This comparison is indicative only, since the classical taggers are trained with nearly $10^7$ jets, whilst our single-qubit tagger is trained on only $10^5$ jets.
Advanced classical ML models do achieve higher AUCs, as shown in \cite{ATLAS:2024rua}, but this result marks, to our knowledge, the first report of a quantum jet tagger outperforming a classical method.

\begin{table*}[!ht]
    \caption{Quark--gluon tagging performance on the Pythia Energy Flow dataset~\cite{Komiske:2018cqr,Komiske:2019data}. The table is sorted by decreasing AUC. The reported uncertainty is calculated as the quadrature sum of statistical uncertainty and standard error over ten random initialisations of network weights. 
    Classical tagger results are taken from \cite{Komiske:2018cqr}.}
    \label{tab:komiske}
    \begin{ruledtabular}
    \begin{tabular}{lcccccc}
     Model & $N_{\rm qubit}$ & $N_{\rm param}$ & AUC & Accuracy & ${\rm Rej}_{50\%}$ & ${\rm Rej}_{80\%}$ \\ \colrule
     \multicolumn{7}{l}{\textit{Quantum}} \\[2pt]
     Nominal $L=3$ & 1 & 107 & {0.868 $\pm$ 0.001} & {0.792 $\pm$ 0.001} & {23.4 $\pm$ 0.6} & {4.54 $\pm$ 0.06} \\
     IRC-safe $L=1$ & 1 & 8 & {0.815 $\pm$ 0.001} & {0.746 $\pm$ 0.001} & {15.8 $\pm$ 0.4} & {2.85 $\pm$ 0.03} \\
     QGNN & 5 & 30 & {0.805 $\pm$ 0.001} & {0.738 $\pm$ 0.001} & {11.6 $\pm$ 0.2} & {2.85 $\pm$ 0.03} \\
     QTTN & 7 & 268 & {0.791 $\pm$ 0.001} & {0.724 $\pm$ 0.001} & {11.7 $\pm$ 0.2} & {2.46 $\pm$ 0.02} \\
     1P1Q VQC & 10 & 32 & {0.559 $\pm$ 0.042} & {0.502 $\pm$ 0.002} & {2.97 $\pm$ 0.40} & {1.40 $\pm$ 0.07} \\
     \colrule
     \multicolumn{4}{l}{\textit{Classical}} \\[2pt]
     PFN~\cite{Komiske:2018cqr} & --- & --- & {0.8911 $\pm$ 0.0008} & --- & {30.8 $\pm$ 0.4} & --- \\
     EFN~\cite{Komiske:2018cqr} & --- & --- & {0.8824 $\pm$ 0.0005} & --- & {28.6 $\pm$ 0.3} & ---
    \end{tabular}
    \end{ruledtabular}
\end{table*}

The quark--gluon tagging performance on the Energy Flow dataset is summarised in Table~\ref{tab:komiske}.
On this task, the QGNN is considerably stronger than in top quark tagging, reaching an AUC of $0.805$, ahead of the QTTN at $0.791$.
The nominal configuration of our circuit achieves an AUC of $0.868$ and a background rejection of $23.4$ at $\varepsilon_S = 50\%$, twice that of either of these baselines.
The IRC-safe configuration exceeds both the QGNN and the QTTN in AUC, in accuracy, and in background rejection at $\varepsilon_S = 50\%$, where it improves on the QGNN by a factor of 1.4.
At $\varepsilon_S = 80\%$, its rejection of $2.85$ is the same as that of the QGNN.
The 1P1Q circuit is unstable with respect to the random initialisation on this dataset, with six of the ten trainings converging to an AUC of $0.661$ and the other four yielding AUCs below $0.5$, which explains its large uncertainties in Table~\ref{tab:komiske}.
With only 107 parameters and a tenth of the training jets, the nominal configuration of our circuit comes within $0.014$ and $0.023$ in AUC of the classical EFN and PFN~\cite{Komiske:2018cqr}, respectively, both of which were trained on $10^6$ jets.


\section{\label{sec:discussion}Discussion}

We present a QML jet tagging algorithm that sequentially encodes the kinematics of jet constituents as rotations of a single qubit.
The circuit is a quantum circuit in the operational sense, consisting of a sequence of unitary single-qubit gates followed by measurements of Pauli operators.
It can be executed on any gate-based quantum processor.
A noise-model simulation, presented in Appendix~\ref{appendix:noise}, indicates that the noise of a present quantum processor has almost no effect on its performance.
The circuit does not use the resources from which a quantum computational advantage could arise: a single qubit cannot be entangled, and its state space does not grow with the size of the input.
The final quantum state can be computed exactly on a classical computer, at a cost that scales linearly with the number of constituents.
This cost is lower than that of an execution on a quantum processor, where the expectation values in Eq.~\ref{eq:state_bloch_vec} have to be estimated from repeated preparations and measurements of the state.
We therefore make no claim of quantum advantage.

On the two jet tagging tasks studied, the nominal configuration of our circuit achieves higher performance than any previously published quantum tagger and is competitive with established classical architectures.
With only 107 trainable parameters, it surpasses the published performance of the EFN and ResNet~50 on the ATLAS top quark tagging dataset, despite those models having roughly $10^4$ times more parameters.
It remains within 0.023 to 0.047 in AUC of the other four classical taggers reported in Ref.~\cite{ATLAS:2024rua}, and within 0.014 and 0.023 of the EFN and PFN, respectively, in quark--gluon tagging.
It should be noted that these classical taggers were trained on larger datasets, and a comparison on an equal footing would require training them on the $10^5$ jets used here.

Our circuit provides an entanglement-free, single-qubit reference against which multi-qubit quantum jet taggers can be benchmarked.
Even in its IRC-safe configuration, with eight trainable parameters, it achieves a higher AUC on both tasks than the three multi-qubit taggers considered here, which have between 30 and 268 parameters.
The quantum registers of these taggers hold between five and ten constituents or tree nodes (in the case of the QTTN), whereas the jets contain 56 constituents on average in the ATLAS dataset and 43 in the Energy Flow dataset.
This mismatch between the register size and the number of particles is a central obstacle for quantum models of collider data.
Our circuit removes this obstacle, since additional constituents increase the depth of the circuit and not its qubit count.
The model can therefore serve as a foundation for future QML development in high-energy physics.

\begin{figure*}[!t]
    \centering
    \subfloat[\label{fig:score_hist}]{
        \includegraphics[width=0.43\linewidth]{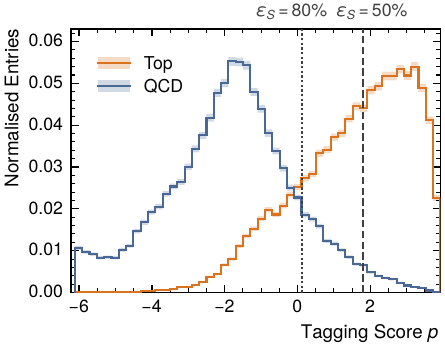}
    }\hfill
    \subfloat[\label{fig:bloch_heatmap}]{
        \includegraphics[width=0.49\linewidth]{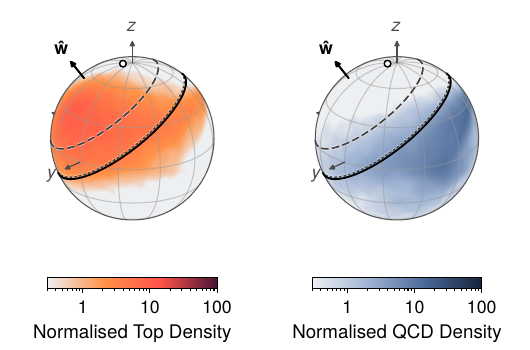}
    }
    \caption{Results of the trained nominal circuit configuration (seed 0) on the $10^5$ ATLAS test jets~\cite{ATLAS:2024rua}, shown as (a) the normalised distribution of the tagging score $p$ for top quark (orange) and QCD jets (blue); and (b) the density of the final Bloch vectors $\mathbf{r}_{\vert\psi\rangle}$ on the Bloch sphere for top quark jets and QCD jets, relative to a uniform distribution and smoothed with a kernel of angular width $2.5^\circ$.
    The dashed and dotted lines are the thresholds $\varepsilon_S = 50\%$ and $80\%$, respectively.
    The open marker in (b) represents the initial state $V\vert0\rangle$, and the solid circle corresponds to the tagging score $p = 0$.
    }
    \label{fig:atlas_bloch_score}
\end{figure*}

\begin{acknowledgments}
The authors would like to acknowledge R.~Jenkinson for insightful discussions and support.
Z.~Z. is grateful to J.~Latorre for valuable discussions during the 2025 summer school \textit{Advanced Artificial Intelligence for Precision High Energy Physics}.

Y.~P. and E.~S. are supported by the UK Research and Innovation (UKRI), Engineering and Physical Sciences Research Council (EPSRC), under Grant No. EP/Z533865/1.
The project was selected by the European Research Council (ERC), and funded by UKRI.

\end{acknowledgments}

\appendix

\section{\label{appendix:score}Readout axis and tagging score}

The tagging score of Eq.~\ref{eq:score} can be interpreted as the expectation value of a single observable, $S$, in the final state of the qubit:
\begin{equation}
    p = \bra{\psi} S \ket{\psi}, \quad \text{where } S = \mathbf{w} \cdot {\bm \sigma} + c \mathds{1}.
\end{equation}
The observable $S$ is defined by four trainable parameters, and is trained jointly with the gates of the circuit to separate the two classes of jets.

The eigenstates of $S$ are $\ket{\pm\hat{\mathbf{w}}}$, where $\hat{\mathbf{w}} = \mathbf{w}/\vert\mathbf{w}\vert$ is what we call the \textit{readout axis}, and their eigenvalues are $c \pm \vert\mathbf{w}\vert$.
On the Bloch sphere, the two eigenstates are the points $\pm\hat{\mathbf{w}}$ at which the tagging score takes its largest and smallest values, respectively, equal to the corresponding eigenvalues.
Elsewhere on the Bloch sphere, the tagging score lies strictly between the two eigenvalues, $c - \vert\mathbf{w}\vert < p < c + \vert\mathbf{w}\vert$.
The closer the final Bloch vector of a jet is to $+\hat{\mathbf{w}}$, the more signal-like the jet; the closer it is to $-\hat{\mathbf{w}}$, the more background-like.
Quantitatively, $p = \vert\mathbf{w}\vert \cos\theta + c$, where $\theta$ is the angle between the final Bloch vector $\mathbf{r}_{\vert\psi\rangle}$ and the readout axis.
Contours of constant tagging score are circles about $\hat{\mathbf{w}}$ on the Bloch sphere.
Any threshold $p > t$ defines a spherical cap about $\hat{\mathbf{w}}$ with half-angle
\begin{equation}
    \theta_t = \arccos{\frac{t-c}{\vert\mathbf{w}\vert}}\,,
\end{equation}
which covers a fraction $(1-\cos{\theta_t})/2$ of the sphere.
This is illustrated in Fig.~\ref{fig:atlas_bloch_score} using the results of the nominal configuration on the ATLAS test jets.
For this model, $\vert\mathbf{w}\vert = 5.02$ and $c = -1.09$, so the circle $p = 0$ lies at $\theta_0 = 77.4^\circ$ and encloses 39\% of the sphere, which holds 81.6\% of the top quark jets and 14.2\% of the QCD jets.
The circle of the $\varepsilon_S = 50\%$ working point lies at $54.8^\circ$ and encloses 21\% of the sphere and 2.6\% of the QCD jets.

\section{\label{appendix:reproduced}Implementation of the QGNN, 1P1Q and QTTN}
To our knowledge, no source code has been released for the QGNN~\cite{Jobilal:2026iue}, 1P1Q variational quantum circuit (VQC)~\cite{Bal:2025ydm}, and QTTN~\cite{Napolitano:2026gge} taggers.
The benchmark results presented in Section~\ref{sec:results} are therefore obtained with our own custom implementations of each network.
Each circuit is implemented as a state-vector simulation in JAX~\cite{jax2018github} from the description in its original publication, and its output is cross-checked against an independent implementation in PennyLane~\cite{bergholm2022pennylaneautomaticdifferentiationhybrid}.

To validate our implementations, we train each model on the dataset used in the original work with the training configuration described there, and compare the resulting AUC with the published value in Table~\ref{tab:reproduced}.
The QGNN is trained on the Pythia quark and gluon jet dataset~\cite{Komiske:2018cqr,Komiske:2019data}, the 1P1Q VQC on the JetClass dataset~\cite{Qu:2022mxj,jetclass}, and the QTTN on the JetGame dataset~\cite{jetgame}.
For the 1P1Q VQC and the QTTN, the task is to distinguish top quark jets from QCD jets.
The learning rate, batch size and number of epochs of the 1P1Q VQC are not given in \cite{Bal:2025ydm}; we use the Adam optimiser with a learning rate of 0.01, reduced by a factor of 0.7 every 60 epochs, for 300 epochs with a batch size of 64.
Each model is trained three times, with the parameters initialised using random seeds 0, 1, and 2, and we report the test AUC of the run with the highest validation AUC.
The QGNN reaches an AUC of 0.804, in agreement with the published $0.806 \pm 0.012$.
The 1P1Q VQC reaches an AUC of 0.886, identical to the published value, and its trained scaling factor converges to $f=7.278$, close to the published value of 7.268.
The QTTN reaches an AUC of 0.907, which is 0.009 above the published 0.898.

\begin{table}[!h]
    \caption{AUCs of our implementations of the QGNN, the 1P1Q VQC and the QTTN, each trained on the dataset and with the configuration of its original publication, compared with the published values. $N_{\rm param}$ is the number of trainable parameters. The statistical uncertainty of the reproduced AUCs is 0.004 for the QGNN and the 1P1Q VQC and 0.001 for the QTTN.}
    \label{tab:reproduced}
    \begin{ruledtabular}
    \begin{tabular}{lcccc}
    Circuit & $N_{\rm param}$ & Dataset & Reproduced & Published \\ \colrule
    1P1Q VQC & 32 & JetClass & 0.886 & 0.886 \\
    QTTN & 268 & JetGame & 0.907 & $0.898 \pm 0.001$ \\
    QGNN & 30 & Pythia q/g & 0.804 & $0.806 \pm 0.012$
    \end{tabular}
    \end{ruledtabular}
\end{table}

\section{\label{appendix:noise}On a simulated quantum processor}

The results in Section~\ref{sec:results} are obtained from an exact calculation of the final state of the qubit.
On a quantum processor (QPU), each expectation value in Eq.~\ref{eq:state_bloch_vec} is estimated from a finite number, $n_{\rm shots}$, of repeated preparations and measurements of the state (shots).
The gates and the measurements are subject to errors.
In this appendix, we estimate the size of both effects by simulating the execution of the trained nominal configuration (seed 0) on the $10^5$ ATLAS test jets with Qiskit~\cite{javadiabhari2024quantumcomputingqiskit}, using the noise model of the 156-qubit IBM Heron~r3 processor \texttt{ibm\_pittsburgh}.

For each jet, the circuit is translated into the native single-qubit gates of the quantum processor, $R_Z$ and $\sqrt{X}$, and the three expectation values in Eq.~\ref{eq:state_bloch_vec} are each estimated from $n_{\rm shots}$ shots.
The tagging score follows from Eq.~\ref{eq:score} with the trained $\mathbf{w}$ and $c$, and no error mitigation is applied.
We consider two ways of executing the circuit.
\paragraph{Merged} All the gates in Eq.~\ref{eq:circuit} are merged into a single ${\rm SU}(2)$ rotation, which is implemented with two $\sqrt{X}$ gates for any number of constituents and layers. This is the default behaviour of Qiskit.
\paragraph{Unmerged} Every gate of the circuit in Eq.~\ref{eq:circuit} is executed as a separate rotation, which requires 352 $\sqrt{X}$ gates per jet on average, up to a maximum of 1216.

The noise model is built from a calibration snapshot of the QPU taken in April 2026.
It assigns a depolarising error and thermal relaxation to each $\sqrt{X}$ gate and an assignment error to each measurement, while the $R_Z$ rotations are changes of the reference frame and carry no error.
We simulate qubit 13, the qubit whose calibration values are closest to the medians of the processor.
In the noise model, this qubit has a $\sqrt{X}$ error of $2.01\times 10^{-4}$, a readout error of $0.5\%$, a relaxation time of $T_1 = 334~\mu$s and a dephasing time of $T_2 = 351~\mu$s.

\begin{figure}[!b]
    \centering
    \includegraphics[width=0.9\linewidth]{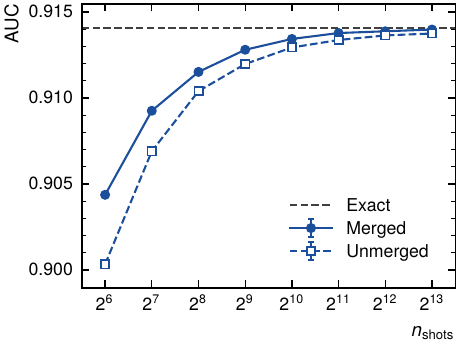}
    \caption{AUC of the trained nominal configuration (seed 0) on the $10^5$ ATLAS test jets~\cite{ATLAS:2024rua} in a simulated execution on an IBM Heron processor, as a function of the number of shots per Pauli operator, $n_{\rm shots}$, for the merged (filled circles) and the unmerged (open squares) execution of the circuit.
    Each point is the mean over five independent repetitions.
    The error bars are the standard error of the mean and are smaller than the markers; they account for the shot sampling only, and not for the statistical uncertainty of the test sample, which is common to all points and to the exact calculation.
    The dashed line is the AUC of the exact calculation.}
    \label{fig:qpu_auc_shots}
\end{figure}

Figure~\ref{fig:qpu_auc_shots} shows the AUC of the two executions as a function of $n_{\rm shots}$, compared with the exact calculation.
In the merged execution, the AUC at 1024 shots is 0.0006 below the exact value.
This difference comes from the statistical uncertainty of the measured expectation values alone.
With infinitely many shots the exact AUC is recovered, since the error of the two $\sqrt{X}$ gates is negligible and a readout error changes all Bloch vectors in the same way, which leaves the ordering of the tagging scores unchanged.
In the unmerged execution, the AUC at 1024 shots is 0.0011 below the exact value, and with infinitely many shots the exact AUC is approached but not fully recovered.
This is because the gate errors accumulate along the circuit and shorten the Bloch vector by an amount that grows with the number of gates.
The shortening thus differs from jet to jet, which changes the ordering of the tagging scores.

These numbers are obtained from a noise model and not from a measurement. The model contains no coherent gate errors, no leakage and no drift of the calibration, to which the several hundred gates of the unmerged execution would be exposed.
An execution on a quantum processor is left for future work.


\bibliography{bibliography}

\end{document}